\documentclass[10pt,twocolumn]{article}
\usepackage[T1]{fontenc}
\usepackage[utf8]{inputenc}
\usepackage[a4paper,top=22mm,bottom=24mm,left=16mm,right=16mm,columnsep=7mm]{geometry}
\usepackage{helvet}
\usepackage{mathptmx}
\usepackage{amsmath,amssymb}
\usepackage{graphicx}
\usepackage{array,booktabs,multirow,makecell,threeparttable,adjustbox}
\usepackage[font=small,labelfont=bf,labelsep=space]{caption}
\usepackage{titlesec}
\usepackage[superscript,biblabel,nomove]{cite}  
\usepackage[hidelinks]{hyperref}

\renewcommand{\figurename}{Fig.}
\titleformat{\section}{\sffamily\bfseries\normalsize}{}{0pt}{}
\titleformat{\subsection}{\sffamily\bfseries\small}{}{0pt}{}
\titlespacing*{\section}{0pt}{10pt}{3pt}
\titlespacing*{\subsection}{0pt}{7pt}{2pt}
\newcommand{\best}[1]{\textbf{#1}}
\newcommand{\na}{--}

\title{\sffamily\bfseries\LARGE Universal coarse-grained models with equivariant tensor embeddings}
\author{\sffamily Jinwoong Chae$^{1,\dagger}$, Gihyeon Jeon$^{1,\dagger}$ \& Sungwoo Kang$^{1,2\ast}$\\[4pt]
\small\sffamily $^{1}$Computational Science Research Center, Korea Institute of Science and Technology (KIST), Seoul, Republic of Korea.\\
\small\sffamily $^{2}$Division of Nanoscience and Technology, KIST School, University of Science and Technology (UST), Seoul, Republic of Korea.\\[2pt]
\small\sffamily $^{\dagger}$These authors contributed equally to this work and are listed in alphabetical order.\\
\small\sffamily $^{\ast}$e-mail: sung.w.kang@kist.re.kr}
\date{}

\begin{document}
\twocolumn[\maketitle
\begin{quote}\small\sffamily
\textbf{Graph neural networks that represent atoms as nodes can accurately describe soft matter systems, but their computational cost often imposes a trade-off between predictive accuracy and system size. Here we present EquiCG, an equivariant coarse-grained architecture for molecular systems. Each rigid or semi-rigid group of atoms, such as a molecule, a building block or a polymer fragment, is represented as a single grain. An atomistic graph neural network encodes the internal structure of each grain, and the resulting atomic features are pooled into tensor-valued grain embeddings. Message passing is then performed between grains using these tensor embeddings. We evaluate EquiCG across three tasks, including property prediction for molecular crystals, interatomic potential development for molecular liquids, polymers and amorphous and crystalline organic materials, and diffusion-model-based structure generation for metal--organic frameworks. Across all these tasks, EquiCG matches or outperforms state-of-the-art models with about 10--50 times fewer parameters.}
\end{quote}\vspace{6pt}]

\begin{figure*}[t!]
\centering
\includegraphics[width=\textwidth]{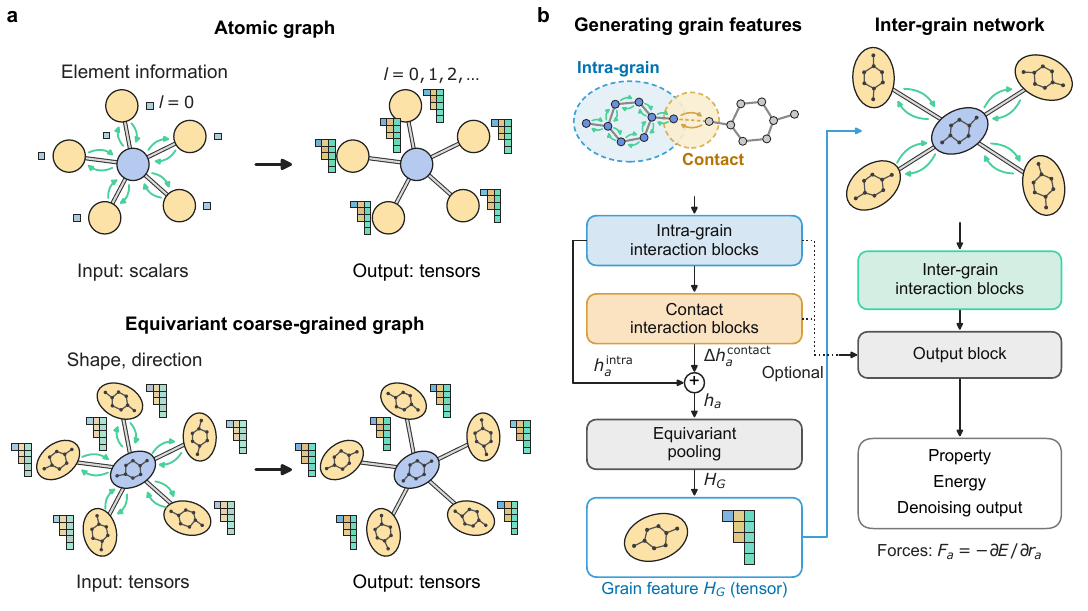}
\caption{\textbf{EquiCG architecture.} \textbf{a}, Schematic illustration of (top) conventional message passing on an atomic graph, and (bottom) the equivariant coarse-grained graph of EquiCG. Node features are drawn as columns of one, three and five boxes for the degrees $l=0$, 1 and 2. \textbf{b}, Architecture of EquiCG: (left) the computation of the grain features from the atoms (left) and (right) the inter-grain network. The intra-grain interaction blocks pass messages between the atoms of a grain (blue region), and the contact interaction blocks pass messages between atoms of different grains (orange region). The inter-grain interaction blocks pass messages between grains, and the output block gives a property, an energy or denoising outputs. The interaction block and the equivariant pooling are shown in Supplementary Fig.~\ref{fig:s_arch} and described in Methods.}
\label{fig:overview}
\end{figure*}

Graph neural networks (GNN) have become the standard way to describe atomic environments. They represent a material as a graph whose nodes are atoms and whose edges connect neighboring atoms, and predict materials properties directly from the structure.\cite{xie2018cgcnn,choudhary2021alignn} One of the most active areas of GNN research is the development of machine-learning interatomic potentials (MLIPs),\cite{behler2007} which are trained on density functional theory (DFT) data to predict the energy and atomic forces of a structure from its atomic positions and chemical species. Recently, equivariant GNNs that use tensors to represent node and edge features have achieved high accuracy and data efficiency while scaling to large datasets spanning the periodic table and demonstrating remarkable extrapolation capabilities.\cite{batzner2022nequip,batatia2022mace,unke2021mlff,chen2022m3gnet,deng2023chgnet,takamoto2022pfp,batatia2025macemp,kim2026sevennetomni,wood2025uma,kang2024extrapolate}

While GNNs have been widely adopted for inorganic materials, soft matter systems have benefited less from these advances. In the case of MLIPs, although models have been developed for liquid electrolytes,\cite{dajnowicz2022electrolyte,magdau2023ecemc,gong2025bamboo,ju2025electrolyte} polymers\cite{hong2021polymer,simm2026simpoly} and organic molecules,\cite{kovacs2025maceoff} their routine use in these fields remains limited. A central challenge is that soft matter simulations require both an accurate description of long-range interactions and access to large length and time scales, two requirements that existing ML models struggle to meet simultaneously. In equivariant GNNs, information propagates between neighboring nodes through message passing, with each successive layer extending the effective receptive field of the model.\cite{kang2024extrapolate,batatia2025design} However, increasing the number of message-passing layers reduces computational speed and increases memory consumption. An alternative is a short-range model\cite{musaelian2023allegro} with explicit long-range interaction terms.\cite{cheng2025les,ko2021fourth} These additional terms can incur substantial memory overhead and scale as $\mathcal{O}(N\log N)$ at best (for Coulomb interaction) with the number of atoms $N$, again limiting the accessible simulation size. ML models have also been developed using coarse-grained (CG) representations,\cite{wang2019cgnets,husic2020cggnn,majewski2023cgprotein,duschatko2024cg,lee2024rdxcg,rocken2024solvation} in which groups of atoms are mapped onto individual interaction sites. However, conventional CG representations struggle to capture the shape and anisotropy of the underlying atomic groups and inherently sacrifice all-atom resolution.

In our recent work, we proposed an equivariant coarse-graining approach for soft matter systems in which grains are embedded as tensors rather than scalars.\cite{kang2026cgaaff} The tensor features encode the shape and orientation of each grain and allow the model outputs to be mapped back to an all-atom representation. When applied to MLIPs, this approach yielded high computational efficiency but lacked transferability across systems. Because grain types were predefined for embedding, each model was restricted to the system for which it was trained. In the same work, we proposed a more general approach in which the atoms within each grain are represented as a graph and their features are aggregated through sum pooling to obtain the grain features. This idea was subsequently implemented in a generative flow model for molecular crystals.\cite{egg2026cgomatg} However, it remains unclear whether equivariant coarse-graining method can be universally applied across tasks, including property prediction, force field construction and generative modeling, and across systems, including polymers, molecular crystals, metal--organic frameworks (MOFs) and organic liquids.

Here we present EquiCG, a universal coarse-grained architecture based on equivariant tensor embeddings, and evaluate it across three tasks, namely property prediction, interatomic potential development and generative modeling. For property prediction, we benchmark EquiCG on molecular crystals against the models evaluated in ref.~\citen{feng2025mcrt}. For interatomic potentials, we compare EquiCG with atomistic graph models for a liquid electrolyte, a molecular crystal~\citen{kang2026cgaaff} and a diverse set of polymers from the OPoly26 dataset.\cite{levine2025opoly26} For generative modeling, we apply EquiCG as a diffusion model for MOF structure prediction. Across all three tasks, the same architecture achieves performance comparable to or better than that of state-of-the-art models at a lower computational cost.


\begin{table*}[t!]
\centering
\caption{\textbf{Property prediction for molecular crystals.} MAE on the test sets of the six data sets released with MCRT,\cite{feng2025mcrt} with the training, validation and test splits of that work. The lowest error for each property is in bold. LE, lattice energy; MC, methane deliverable capacity; MD, methane diffusivity; CM, charge mobility. LE\_all contains the lattice energies of the crystal structure prediction (CSP) landscapes of the molecule T2 and nine related hydrogen-bonding molecules; LE\_T2 and LE\_T2A are its subsets for the CSP landscapes of T2 and of T2A, respectively. The size of each data set (number of structures) is given in parentheses. RF, random forest; KRR, kernel ridge regression; CT, Crystal Twins.}
\label{tab:property}
\begin{threeparttable}
\footnotesize\setlength{\tabcolsep}{4pt}\renewcommand{\arraystretch}{0.95}
\begin{tabular}{l ccccc cc c}
\toprule
Property (size, unit) & RF$^{\dagger}$ & KRR$^{\dagger}$ & CGCNN$^{\dagger}$ & ALIGNN$^{\dagger}$
 & CT$^{\dagger}$ & \makecell{MCRT$^{\dagger}$\\(w/o pretraining)} & MCRT$^{\dagger}$ & \makecell{EquiCG\\(this work)} \\
\midrule
Parameters & \na & \na & 1.27M & 4.11M & 0.089M & 91.9M & 91.9M & 12.6M \\
\midrule
LE\_all (70k, kJ\,mol$^{-1}$)                         & 7.79  & 6.90  & 5.95  & 2.68  & 4.85  & 3.31 & 2.34 & \best{1.11} \\
LE\_T2 (8k, kJ\,mol$^{-1}$)                           & 7.79  & 8.44  & 6.13  & 3.45  & 5.21  & 3.84 & 2.96 & \best{1.43} \\
LE\_T2A (1k, kJ\,mol$^{-1}$)                          & 3.34  & 3.96  & 3.20  & 3.27  & 3.19  & 2.98 & 2.15 & \best{0.88} \\
MC (5k, v\,STP\,v$^{-1}$)                             & 11.60 & 11.75 & 15.87 & 12.17 & 14.53 & 9.88 & 8.82 & \best{7.53} \\
MD (5k, $10^{-8}$\,cm$^{2}$\,s$^{-1}$)                & 0.75  & 0.68  & 1.08  & 0.79  & 0.92  & 0.50 & \best{0.42} & 0.49 \\
CM (1k, cm$^{2}$\,V$^{-1}$\,s$^{-1}$)                 & 0.59  & 0.60  & 0.70  & 0.62  & 0.62  & 0.62 & \best{0.52} & 0.55 \\
\bottomrule
\end{tabular}
\begin{tablenotes}\scriptsize
\item[$\dagger$] Values taken from ref.~\citen{feng2025mcrt}.
\end{tablenotes}
\end{threeparttable}
\end{table*}

\begin{figure*}[t!]
\centering
\includegraphics[width=0.735\textwidth]{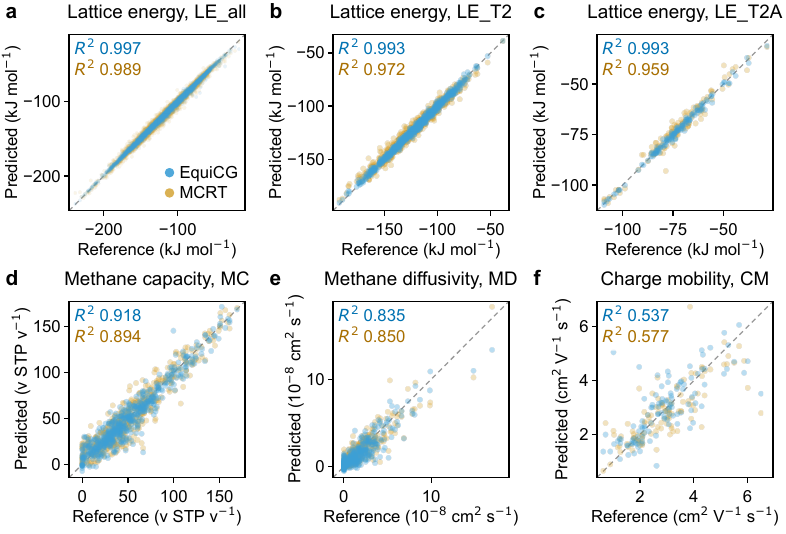}
\caption{\textbf{Property prediction for molecular crystals.} Predictions of EquiCG and MCRT against the reference values on the test sets of the six benchmarks of Table~\ref{tab:property}. \textbf{a}, Lattice energy, LE\_all. \textbf{b}, Lattice energy, LE\_T2. \textbf{c}, Lattice energy, LE\_T2A. \textbf{d}, Methane deliverable capacity. \textbf{e}, Methane diffusivity. \textbf{f}, Charge mobility. EquiCG (blue) is drawn over MCRT (orange), whose predictions for the same test structures were released with MCRT.\cite{feng2025mcrt} The coefficient of determination ($R^2$) of each model is given in each panel.}
\label{fig:property}
\end{figure*}
\begin{figure*}[t!]
\centering
\includegraphics[width=\textwidth]{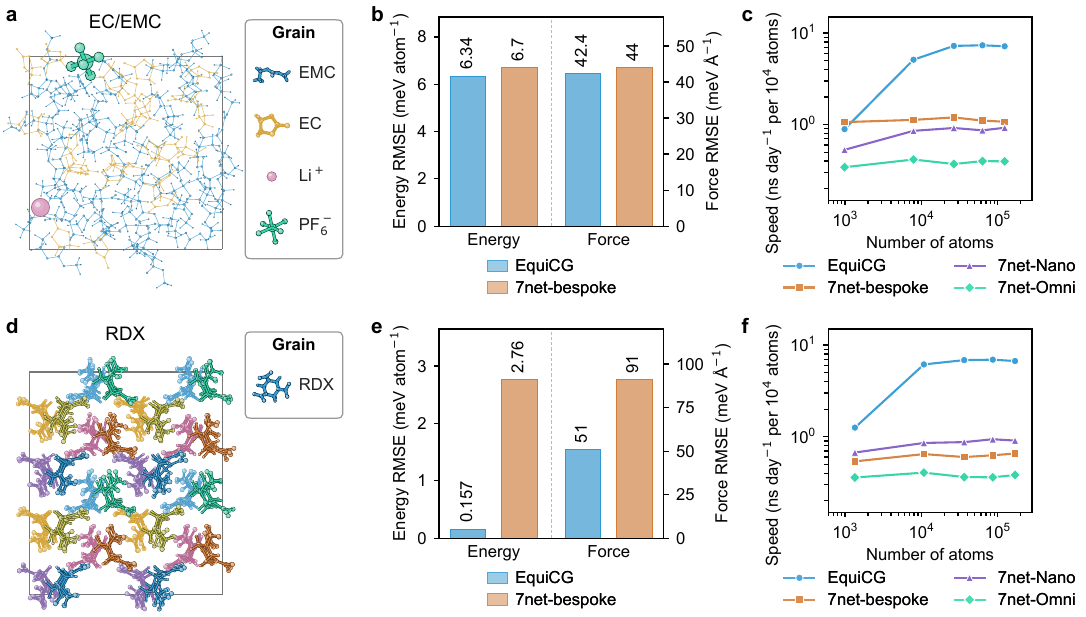}
\caption{\textbf{Bespoke MLIPs.} Results for \textbf{a}--\textbf{c}, EC/EMC electrolyte and \textbf{d}--\textbf{f}, RDX crystal. \textbf{a},\textbf{d}, Simulation cells used for the experiments. \textbf{b},\textbf{e}, Root-mean-square errors (RMSEs) of the energy (left axis) and forces (right axis) for EquiCG and 7net-bespoke. The 7net-bespoke values are taken from ref.~\citen{kang2026cgaaff}. The same 7net-bespoke models are used for the speed (Supplementary Table~\ref{tab:s_models}). \textbf{c},\textbf{f}, Speed of MD simulations at a time step of 1~fs against the number of atoms, for EquiCG, 7net-bespoke and the universal models 7net-Nano and 7net-Omni on one RTX PRO 6000 Blackwell GPU. The tensor products of all models computed by LunaTP.\cite{zhou2026lunatp}}
\label{fig:bespoke}
\end{figure*}

\section{Results}
\subsection{Equivariant coarse-grained architecture}

EquiCG replaces the atoms by grains as the nodes, and gives each grain tensor-valued features (Fig.~\ref{fig:overview}a). Message passing is then performed at the grain level rather than at the atomic level. A grain is a predefined group of atoms that can represent a molecule in a crystal or liquid, a fragment of a polymer chain, or a metal cluster or an organic linker in a MOF. Grains can be assigned either manually or automatically according to predefined rules. 

The features of each grain are constructed by pooling the features of its constituent atoms (Fig.~\ref{fig:overview}b). Atomic features are first generated by an intra-grain network, in which message passing is restricted to atoms within the same grain. To better capture interactions between grains, we introduce an additional contact network, in which message passing occurs exclusively between atoms belonging to different grains and separated by less than a specified cutoff distance. The atomic features generated by the intra-grain and contact networks are then pooled equivariantly through a linear combination of sum pooling and attention-based pooling. Each grain is assigned a position corresponding to the mean coordinates of its constituent atoms. The resulting grain features are then updated through message passing between grains in the inter-grain network. As tensor-valued representations, the grain features encode both the shape and orientation of each grain. The output blocks provide predictions for individual grains. EquiCG also supports per-atom predictions in the output block, in which case the per-grain outputs are fed back into the additional inter-grain network for further processing. The detailed model architecture is shown in Supplementary Fig.~\ref{fig:s_arch}.

The intra-grain and contact networks use cutoffs of 5--6~\AA, which resolve the local environment of each atom. The inter-grain network, in contrast, uses a cutoff of about 10--20~\AA, depending on the model. Each inter-grain edge carries one message computed from the feature of the source grain, so the cost of the long-range message passing scales with the number of pairs of grains rather than of atoms. As a result, the computational cost of message passing can be substantially lower than that in fully atomistic graphs.

\subsection{Property prediction for molecular crystals}
We first test EquiCG on six property benchmarks for molecular crystals: the lattice energies of three sets of crystals, the methane deliverable capacity, the methane diffusivity and the charge mobility. The benchmarks and their training, validation and test splits are those released with MCRT,\cite{feng2025mcrt} a pretrained transformer model for these materials. We compare EquiCG with the models evaluated in that work: random forest (RF), kernel ridge regression (KRR), CGCNN,\cite{xie2018cgcnn} ALIGNN,\cite{choudhary2021alignn} Crystal Twins (CT)\cite{magar2022ct} and MCRT with and without pretraining. Every molecule is one grain, and the property of a crystal is the mean of the grain-wise outputs.

EquiCG achieves the lowest error on four of the six benchmarks (Table~\ref{tab:property}). Across all three lattice-energy datasets, its mean absolute error (MAE) is less than half that of the best-performing model in the literature, MCRT fine-tuned from a pretrained model. For methane diffusivity and charge mobility, EquiCG exhibits higher errors than fine-tuned MCRT. However, as shown in Fig.~\ref{fig:property}, these two datasets are relatively small and exhibit high prediction errors across models, suggesting that these properties are particularly challenging to predict with limited training data. Notably, EquiCG outperforms MCRT trained from scratch with approximately eight times fewer parameters, highlighting its parameter efficiency.

\subsection{Machine-learning interatomic potentials}
We train EquiCG as an MLIP for two systems previously studied in ref.~\citen{kang2026cgaaff}, a liquid electrolyte containing ethylene carbonate (EC), ethyl methyl carbonate (EMC) and LiPF$_6$, and crystalline and disordered RDX (Fig.~\ref{fig:bespoke}a,e). Following the previous study, each molecule and ion is treated as a single grain. We compare EquiCG with the bespoke SevenNet models from the same study (hereafter, 7net-bespoke),\cite{park2024sevennet} and trained on data from the same source. EquiCG achieves lower root-mean-square errors (RMSEs) in both energies and forces than 7net-bespoke for both systems (Fig.~\ref{fig:bespoke}b,e), with only 0.2 million parameters, less than half the number of parameters in 7net-bespoke (Supplementary Table~\ref{tab:s_models}). For EC/EMC, the differences are modest, with EquiCG reducing both errors by a few percent. For RDX, the improvement is considerably more pronounced, with EquiCG reducing the energy RMSE by a factor of approximately 17 and the force RMSE by 44\%.

We then compare the simulation speed (Fig.~\ref{fig:bespoke}c,f). For the smallest cells (about 1,000 atoms), EquiCG shows comparable speed to 7net-bespoke and 7net-Nano. The time per step varies little with system size in this regime, suggesting a nearly size-independent overhead, which may arise because EquiCG builds three interaction graphs per step (intra-grain, contact and inter-grain), whereas an atomic model builds one. As the system size increases, EquiCG becomes much faster. For cells of about 30,000 atoms, EquiCG is 6 and 11 times faster than 7net-bespoke for EC/EMC and RDX, respectively, 8 times faster than 7net-Nano pretrained model,\cite{oh2026lightweight} for both systems, and 20 and 19 times faster than 7net-Omni pretrained model.\cite{kim2026sevennetomni} The advantage over 7net-bespoke persists up to the largest cells that we test, of 122,875 and 168,000 atoms. In addition, MD simulations with EquiCG remain stable for systems containing approximately 30,000 atoms, with no observable energy drift over 100~ps (Supplementary Fig.~\ref{fig:s_nve}).

\begin{figure}[tbp]
\centering
\includegraphics[width=0.87\columnwidth]{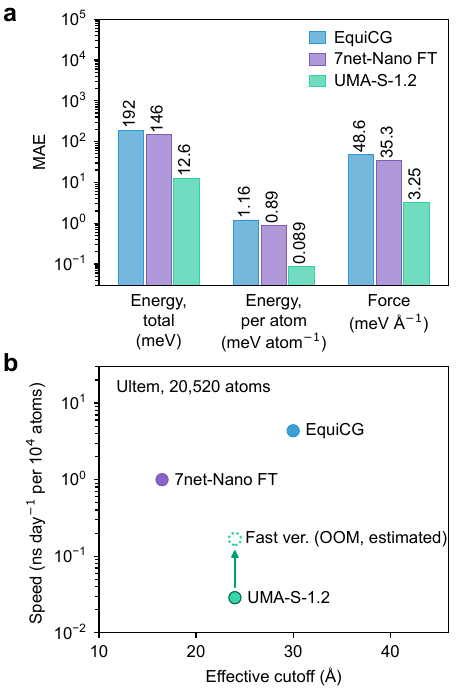}
\caption{\textbf{Universal MLIPs for polymers.} \textbf{a}, MAE of the total energy, of the energy per atom and of the forces on the OPoly26 validation set, for EquiCG, fine-tuned 7net-Nano (7net-Nano FT) and UMA-S-1.2. \textbf{b}, Speed of MD simulations against the effective cutoff for a cell of the polyetherimide Ultem with 20,520 atoms on one RTX PRO 6000 Blackwell GPU. EquiCG and 7net-Nano FT are accelerated with LunaTP.\cite{zhou2026lunatp} UMA-S-1.2 is evaluated in its general inference mode because its faster mode exceeds the available GPU memory at this system size. The open circle with a dotted outline, labeled Fast ver. (OOM, estimated), where OOM means out of GPU memory, and marked by an arrow from UMA-S-1.2, is the estimated speed of UMA-S-1.2 in the faster mode, obtained by scaling the measured speed by the ratio of the times per step of the two modes (5.9) for the largest cell for which both could be run (7,398 atoms).}
\label{fig:universal}
\end{figure}

To assess whether a single model can describe diverse chemical space, we train EquiCG on OPoly26,\cite{levine2025opoly26} a data set of DFT calculations for polymers. We compare with two atomic graph models on the same validation frames: 7net-Nano fine-tuned by us on OPoly26 (7net-Nano FT), and UMA-S-1.2,\cite{wood2025uma} a much larger released model whose training data include OPoly26. The errors of EquiCG are comparable to those of 7net-Nano FT (Fig.~\ref{fig:universal}a). 7net-Nano FT generally exhibits slightly lower errors than EquiCG across the dataset categories, although EquiCG achieves a lower energy MAE for lipids (Supplementary Table~\ref{tab:s_opoly}). Notably, EquiCG achieves comparable accuracy to 7net-Nano FT even on the reactive dataset, suggesting that the coarse-graining scheme can also capture chemical reactions with an appropriate assignment of grains. UMA-S-1.2 achieves errors approximately an order of magnitude lower than those of both models. Nevertheless, the force MAE of EquiCG is well within the range reported for MLIPs used in polymer simulations.\cite{hong2021polymer,simm2026simpoly} These studies showed that MLIPs with force MAEs of approximately 100~meV\,\AA$^{-1}$ predicted well physical properties of polymers, such as densities, glass-transition temperature, melting temperature, thermal expansion coefficients, and Young’s modulus. EquiCG achieves a force MAE of approximately half this value, suggesting its potential for predicting bulk polymer properties. However, direct validation of these properties is needed to establish its accuracy in practical simulations in future study.

At this level of accuracy, EquiCG is a balanced model that combines high computational speed with a large effective cutoff (Fig.~\ref{fig:universal}b). For a cell of about 20,000 atoms it is 4.4 times faster than 7net-Nano FT and about 150 times faster than UMA-S-1.2. It also has the largest effective cutoff of the three models, 30~\AA, which comes from two inter-grain interaction blocks with a cutoff of 15~\AA\ between grain centers. In fact, the effective cutoff slightly extends beyond 30~\AA because inter-grain distances are measured between grain centers, while the constituent atoms extend beyond these centers. Similar trends are observed for three other polymer tests, for which EquiCG is 3--4.4 times faster than 7net-Nano FT and 9--10 times faster than 7net-Omni (Supplementary Table~\ref{tab:s_speed}).

\subsection{Diffusion model for metal--organic frameworks}
\begin{figure*}[tp]
\centering
\includegraphics[width=\textwidth]{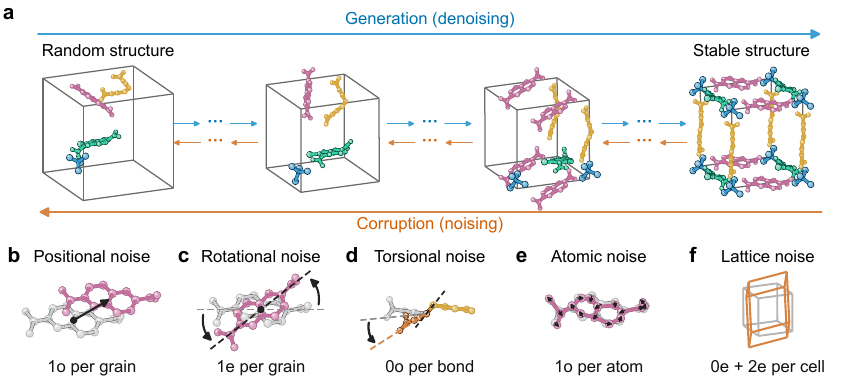}
\caption{\textbf{Diffusion model for MOF structure prediction.} \textbf{a}, Schematic representation of noising and denoising process. Noise for \textbf{b}, position of the building block, \textbf{c}, orientation of the building block, \textbf{d}, torsion angles, \textbf{e}, residual displacements of the atoms, and \textbf{f}, lattice.}
\label{fig:mof}
\end{figure*}

Finally we use EquiCG as the denoising network of a diffusion model that predicts the crystal structure of a MOF from its building blocks. The metal clusters and the organic linkers are given and set as grains, and the lattice and the position and orientation of every block are generated (Fig.~\ref{fig:mof}a and Methods). The models are trained on the BW-DB data set\cite{boyd2019bwdb} with the split of MOFFlow\cite{kim2025mofflow} and tested on the BW-DB test set of AtomMOF.\cite{kim2026atommof}

We train two models where one model treats grain (clusters and linkers) as rigid bodies, and the other model allows disortion of the grains (Fig.~\ref{fig:mof}b--f). In the rigid model every building block keeps a fixed shape, and noise is added to the lattice and to the positions and the orientations of the blocks, as in earlier block-based models.\cite{kim2025mofflow,jiao2025mofbfn} In the torsion model, noise is also added to the torsion angles of the rotatable bonds of the linkers and the metal clusters\cite{jing2022torsional,kim2025mofflow2} and to small residual displacements of their atoms. The scores of the rigid motion are read directly from the equivariant grain features, as a vector for the translation and an axial vector for the rotation of each block. The torsion angles and atomic noises, in contrast, are internal to a grain. Their scores are computed by an atom-level head after the inter-grain network (Supplementary Note~1 and Supplementary Fig.~\ref{fig:s_mofarch}). For a fair test, we assume that the relaxed atomic coordinates are unknown a priori and use the average coordinates of metal clusters in the training set and linker geometries generated using RDKit\cite{rdkit} for the rigid model, as did in ref.~\citen{kim2026atommof}

We compare the generated structures with the reference structures of the BW-DB test set by the match rate, the fraction of test structures for which a generated structure matches the reference, and by the normalized root-mean-square deviation (RMSD) of the matched structures, at site tolerances of 0.3 and 0.5 and for one and five samples per structure (Table~\ref{tab:mof}). We compare with the rigid-body models (MOFFlow,\cite{kim2025mofflow} and MOF-BFN\cite{jiao2025mofbfn}), the torsion-allowed model (MOFFlow-2\cite{kim2025mofflow2}) and the all-atom models (DiffCSP\cite{jiao2023diffcsp} and AtomMOF,\cite{kim2026atommof}) using the values reported with AtomMOF. In rigid and torsion-allowed criteria, EquiCG is the best for every metric. EquiCG obtains these results with 9.4 and 10.7 million parameters, slightly fewer than MOF-BFN and MOFFlow and fourteen times fewer than MOFFlow-2. Between the two EquiCG models, the torsion model gives the lower RMSD in every setting, whereas the rigid model gives the higher match rate at a tolerance of 0.5. Although AtomMOF models outperform EquiCG overall, EquiCG achieves comparable performance with substantially fewer parameters. With five samples per structure and a tolerance of 0.5, the rigid EquiCG model achieves a match rate of 59.2\%, only 1 and 3 percentage points below those of AtomMOF-M and AtomMOF-L, respectively, despite having approximately 14 and 52 times fewer parameters.

\begin{table*}[tp]
\centering
\caption{\textbf{Diffusion model for MOF structure prediction.} Match rate (MR) and normalized RMSD of the matched structures with respect to the reference structures, at two site tolerances (stol) of the structure matcher. With five generated samples per structure, a structure is matched if at least one sample matches, and the RMSD is that of the best sample. The best value within each model category is in bold.}
\label{tab:mof}
\begin{threeparttable}
\footnotesize\setlength{\tabcolsep}{4pt}\renewcommand{\arraystretch}{0.95}
\begin{tabular}{l r cc cc cc cc}
\toprule
 & & \multicolumn{4}{c}{1 sample} & \multicolumn{4}{c}{5 samples} \\
\cmidrule(lr){3-6}\cmidrule(lr){7-10}
 & & \multicolumn{2}{c}{stol = 0.3} & \multicolumn{2}{c}{stol = 0.5} & \multicolumn{2}{c}{stol = 0.3} & \multicolumn{2}{c}{stol = 0.5} \\
\cmidrule(lr){3-4}\cmidrule(lr){5-6}\cmidrule(lr){7-8}\cmidrule(lr){9-10}
Model & Param. & MR (\%) $\uparrow$ & RMSD $\downarrow$ & MR (\%) $\uparrow$ & RMSD $\downarrow$ & MR (\%) $\uparrow$ & RMSD $\downarrow$ & MR (\%) $\uparrow$ & RMSD $\downarrow$ \\
\midrule
\multicolumn{10}{l}{\textit{Rigid models}} \\
MOFFlow$^{\dagger}$   & 22.5M & 5.28 & 0.2036 & 21.93 & 0.3329 & 8.68 & 0.2039 & 32.71 & 0.3290 \\
MOF-BFN$^{\dagger}$   & 11.2M & 6.96 & 0.1979 & 27.66 & 0.3234 & 12.11 & 0.1950 & 40.15 & 0.3131 \\
EquiCG-rigid (this work)                   & 9.4M & \best{10.90} & \best{0.1701} & \best{32.92} & \best{0.2931} & \best{24.35} & \best{0.1637} & \best{59.22} & \best{0.2707} \\
\midrule
\multicolumn{10}{l}{\textit{Torsion models}} \\
MOFFlow-2$^{\dagger}$ & 146M & 8.20 & 0.1894 & 28.71 & 0.3094 & 15.98 & 0.1842 & 43.95 & 0.2925 \\
EquiCG-torsion (this work)                   & 10.7M & \best{10.96} & \best{0.1516} & \best{30.42} & \best{0.2723} & \best{24.63} & \best{0.1388} & \best{54.44} & \best{0.2458} \\
\midrule
\multicolumn{10}{l}{\textit{All-atom models}} \\
DiffCSP$^{\dagger}$  & 12.3M & 0.01 & 0.1554 & 0.23 & 0.3896 & 0.08 & 0.1299 & 0.87 & 0.3982 \\
AtomMOF-M$^{\dagger}$                & 129M & 14.33 & 0.1308 & 37.88 & 0.2542 & 26.67 & 0.1218 & 59.77 & 0.2329 \\
AtomMOF-L$^{\dagger}$                & 491M & \best{15.22} & \best{0.1244} & \best{39.82} & \best{0.2498} & \best{28.97} & \best{0.1168} & \best{62.04} & \best{0.2243} \\
\bottomrule
\end{tabular}
\begin{tablenotes}\scriptsize
\item[$\dagger$] Values taken from ref.~\citen{kim2026atommof}.
\end{tablenotes}
\end{threeparttable}
\end{table*}

\section{Discussion}
We have shown that an equivariant coarse-grained architecture works across many tasks and molecular systems. It pools atomic features into tensor-valued grain features and passes long-range messages between grains, so that efficiently represents systems with repeated units. With only the output block changed, the architecture is used as a property-prediction model, MLIPs and diffusion models. We applied it to molecular crystals, a liquid electrolyte, disordered molecular systems, polymers and MOFs. In each case, its accuracy is competitive with that of established models, and often better with much lower number of parameters.

The approach could be extended in several directions. First, models that add global information to atomic graphs, such as Euclidean fast attention,\cite{frank2026efa} Ewald-based message passing\cite{kosmala2023ewald} and global encodings through virtual nodes,\cite{caruso2026range} could be formulated on grains instead of atoms, which would reduce their cost. Second, the architecture could be applied to other systems that can be divided into grains, such as proteins,\cite{majewski2023cgprotein} and to the structure prediction of molecular crystals on established benchmarks.\cite{hunnisett2024blind,egg2026cgomatg} This scheme could also be extended to inorganic materials with well-defined coordination polyhedra by treating each polyhedron as a grain. Third, coarse-graining can be applied hierarchically across multiple length scales by pooling grains into larger grains in the same way that atoms are pooled into grains. Such a hierarchy could build representations of large biological macromolecules from the bottom up.

\section{Methods}
\subsection{Architecture}
The network is defined with e3nn,\cite{geiger2022e3nn} and its features are direct sums of irreducible representations of O(3). The equivariant operations can be computed with either FlashTP\cite{lee2025flashtp} or LunaTP,\cite{zhou2026lunatp} in training and in inference. The choice changes only the GPU kernels, not the parameters, so a model trained with one can be run with the other. In this work, the models were trained with FlashTP, and all speeds were measured with LunaTP. The constants of the architecture that are not given below are listed in Supplementary Table~\ref{tab:s_const}.

The intra-grain, contact and inter-grain networks are built from the same interaction block (Supplementary Fig.~\ref{fig:s_arch}a). These network architecture follows that of 7net,\cite{park2024sevennet} which is based on the NequIP architecture.\cite{batzner2022nequip} The nodes are atoms in the intra-grain and contact networks. For a node $i$, the block takes the features $\mathbf{h}_j$ of its neighbors $j$ within the cutoff radius and the displacement vectors $\mathbf{r}_{ij}=\mathbf{r}_i-\mathbf{r}_j$. The block first forms the message
\begin{equation}
\mathbf{m}_i=\sum_{j} R(r_{ij})\,\bigl[\mathbf{h}_j\otimes \mathbf{Y}(\hat{\mathbf{r}}_{ij})\bigr],
\end{equation}
where $\mathbf{Y}$ is the vector of spherical harmonics of the direction $\hat{\mathbf{r}}_{ij}$, $\otimes$ is a channel-wise tensor product and $R$ are the weights of the tensor product, one for each coupling of a component of $\mathbf{h}_j$ with a component of $\mathbf{Y}$, given by a multilayer perceptron acting on a radial basis of Bessel functions of the distance $r_{ij}$ with a smooth cutoff. The features are then updated as
\begin{equation}
\mathbf{h}_i'=\mathbf{h}_i+\mathrm{Gate}\bigl(L_{\mathrm{m}}(\mathbf{m}_i)+L_{\mathrm{s}}(\mathbf{h}_i)\bigr),
\end{equation}
where $L_{\mathrm{m}}$ and $L_{\mathrm{s}}$ are equivariant linear layers and Gate is a gate nonlinearity.\cite{weiler2018steerable} The residual term $\mathbf{h}_i$ is added only when the input and the output of the block have the same irreducible representations.

The initial feature of an atom is a learned embedding of its element. The intra-grain interaction blocks pass messages between atoms of the same grain and give the atomic intra-grain features $\mathbf{h}_a^{\mathrm{intra}}$. The contact interaction blocks then start from $\mathbf{h}_a^{\mathrm{intra}}$ and pass messages between atoms of different grains, or of different periodic images of the same grain, so that an atom also sees the atoms of neighboring grains that are close to it. The change that they make to $\mathbf{h}_a^{\mathrm{intra}}$ is the contact update $\Delta\mathbf{h}_a^{\mathrm{contact}}$, which isolates the effect of the neighboring grains on the atom. The atomic features passed to pooling are
\begin{equation}
\mathbf{h}_a=\mathbf{h}_a^{\mathrm{intra}}+\Delta\mathbf{h}_a^{\mathrm{contact}}.
\end{equation}

The pooling has two parts (Supplementary Fig.~\ref{fig:s_arch}b). The first is the sum over the atoms of the grain $G$,
\begin{equation}
\mathbf{p}_G^{\mathrm{sum}}=\sum_{a\in G}\mathbf{h}_a,
\end{equation}
which does not depend on where the atoms lie within the grain. The second is the geometric pooling
\begin{equation}
\mathbf{p}_G^{\mathrm{geo}}=\sum_{a\in G} w_a\,s_a^{\,q}\,R_{\mathrm{p}}(s_a)\,\bigl[\mathbf{h}_a\otimes \mathbf{Y}(\tilde{\mathbf{d}}_{a})\bigr],
\end{equation}
in which each feature is coupled to the direction and the distance of its atom from the grain center, so that the arrangement of the atoms within the grain is retained. Here $\mathbf{d}_a=\mathbf{r}_a-\mathbf{R}_G$ is the position of atom $a$ relative to the grain center $\mathbf{R}_G$, the mean position of the atoms of the grain, $d_a=|\mathbf{d}_a|$ is its distance from the center, and $s_a=d_a/d_G^{\max}$ is this distance in units of the grain radius $d_G^{\max}$. The grain radius is a smooth maximum of $d_a$ over the atoms of the grain, so that the outermost atoms have $s_a\approx 1$ whatever the size of the grain. The weights $R_{\mathrm{p}}$ of this tensor product are given by a multilayer perceptron acting on Gaussian functions of $s_a$ with centers between 0 and 1. The attention weight $w_a$ lets the network choose how much each atom contributes. It lies between 0 and 1 and is computed by a multilayer perceptron from the scalar components of $\mathbf{h}_a$ and from the same Gaussian functions. Two parts of the pooling keep the grain feature a smooth function of the atomic positions there. First, the envelope $s_a^{\,q}$, with a learned exponent $q\geq 1$, vanishes at the center. Second, the unit vector is replaced by $\tilde{\mathbf{d}}_a=\mathbf{d}_a/(d_a^2+\epsilon^2)^{1/2}$ with a small length $\epsilon$, which is close to a unit vector far from the center and shrinks smoothly to zero at the center. The spherical harmonics are evaluated at $\tilde{\mathbf{d}}_a$ as polynomials, without rescaling it to unit length, so that their components of degree $l$ vanish as $d_a^{\,l}$. The two pooled features are concatenated and reduced by an equivariant linear layer to the grain feature
\begin{equation}
\mathbf{H}_G=L_{\mathrm{c}}\bigl[\mathbf{p}_G^{\mathrm{sum}}\,;\,\mathbf{p}_G^{\mathrm{geo}}\bigr],
\end{equation}
which is the initial node feature of the inter-grain network.

The output block depends on the task. For property prediction, a linear layer reads one scalar from the features of each grain after the inter-grain network, and the prediction is the mean of this scalar over the grains of the crystal. For interatomic potentials the energy is
\begin{equation}
E=\sum_{a}\bigl(\varepsilon_a^{\mathrm{intra}}+\varepsilon_a^{\mathrm{contact}}\bigr)+\sum_{G}\varepsilon_G^{\mathrm{inter}}+\sum_a E^{0}_{Z_a},
\end{equation}
where $\varepsilon_a^{\mathrm{intra}}$, $\varepsilon_a^{\mathrm{contact}}$ and $\varepsilon_G^{\mathrm{inter}}$ are linear scalar readouts of $\mathbf{h}_a^{\mathrm{intra}}$, of $\Delta\mathbf{h}_a^{\mathrm{contact}}$ and of the grain features after the inter-grain network, respectively. The reference energy $E^0_Z$ of each element is fitted by least squares to the training energies and can be refined as a trainable parameter. Forces are the negative derivatives of $E$ with respect to the atomic positions; because the grain centers are functions of the atomic positions, the derivative includes the inter-grain term. For the diffusion models, the outputs are read from the grain features after the inter-grain network and, in the torsion model, also from the atomic features, as described below.

\subsection{Property prediction}
The data sets and the training, validation and test splits are those released with MCRT.\cite{feng2025mcrt} Each molecule is one grain. The molecules are identified from the covalent bonds, and two atoms are bonded if their distance, with periodic images, is smaller than 1.2 times the sum of their covalent radii.

The models have 128 channels for each irreducible representation of both parities up to $l_{\max}=2$, five intra-grain, two contact and five inter-grain interaction blocks, and cutoffs of 5~\AA\ for the intra-grain and contact networks and 21~\AA\ for the inter-grain network.

One model is trained once for each property from random initialization with Adam\cite{kingma2015adam} and batches of 12 crystals. The loss is the MAE of the label, standardized with the mean and the standard deviation of the training set. The learning rate rises linearly to $10^{-3}$ over the first five epochs and then follows a cosine decay to zero, and the gradient norm is clipped at 10. Training runs for 150 epochs for LE\_all, 300 for LE\_T2, MC and MD, and 500 for LE\_T2A and CM. The model of the epoch with the lowest validation MAE is evaluated on the test set.

\subsection{Bespoke MLIPs}
The data used for training and validation are obtained from the data sets released with ref.~\citen{kang2026cgaaff}. For EC/EMC we use the released training and validation sets (61,711 and 6,845 frames). For RDX we split the released frames at random into 1,355 training and 151 validation frames. The models have 32 channels and $l_{\max}=1$, with two intra-grain blocks, one contact block and two inter-grain blocks. The inter-grain cutoffs are 10~\AA\ for EC/EMC and 14~\AA\ for RDX. Detailed model settings for EquiCG and 7net are provided in Supplementary Table~\ref{tab:s_models}. The models are trained with Adam in two stages, using batch sizes of 16 (EC/EMC) and 4 (RDX) and a cosine learning-rate schedule with one warm-up epoch in each stage. In the first stage, the models are trained from random initialization for 60 epochs (EC/EMC) and 300 epochs (RDX) at an initial learning rate of $10^{-3}$. The loss function is the sum of the MAEs of the energy per atom and the force components. In the second stage, the models are initialized from the best checkpoints of the first stage and trained for 40 (EC/EMC) and 300 (RDX) epochs with the corresponding RMSE loss at an initial learning rate of $5\times10^{-4}$. The elemental reference energies are initialized by least-squares fitting to the total energies of the training set, and their corrections are optimized jointly with the model parameters in both training stages. The energy RMSE is calculated using the energy error per atom for each frame, whereas the force RMSE is calculated over all force components. The errors of 7net-bespoke are taken from ref.~\citen{kang2026cgaaff}. For RDX, the validation set used in that work differs from our random split.

Simulation speed is evaluated on a single NVIDIA RTX PRO 6000 Blackwell GPU (96~GB). Each model is called 30 times for the energy and forces, with every atom displaced at random by 0.01~\AA\ before each call, and the mean time of the last 20 calls is reported. Neighbor lists are rebuilt at every call for all models, For EquiCG, the lists of atom pairs and of grain-center pairs are built without a Verlet skin (skin of 0~\AA), so no list is reused between calls. The tensor products of all models are computed with LunaTP.\cite{zhou2026lunatp} The 7net models are run with their calculator for the Atomic Simulation Environment (ASE).\cite{larsen2017ase} For the stability test, cells of 29,490 atoms (EC/EMC) and 32,256 atoms (RDX) are equilibrated for 10~ps at 300~K with a Langevin thermostat and then propagated for 100~ps without a thermostat, with a time step of 0.5~fs.

\subsection{Universal MLIP for polymer}
The model is trained on OPoly26\cite{levine2025opoly26} and evaluated on the 191,611 neutral singlet frames of its validation set. Note that the test set used in the reference is not opened in public. Initial grains are assigned from the bond graph of each structure, in which two atoms are bonded if their distance is less than 1.2 times the sum of their covalent radii. Each connected component with at most 15 non-hydrogen atoms, or with a backbone of fewer than four units, is one grain; these are the solvent molecules, the ions and other small molecules. In the remaining components, the polymer chains, repeat units are identified through backbone analysis and used to define the initial grains. The backbone of a chain is the shortest bonded path of non-hydrogen atoms between the two such atoms that are farthest apart in the bond graph. Consecutive backbone atoms of the same ring system form one backbone unit, so rings are never cut, and every other atom, including side chains and hydrogen atoms, belongs to the backbone unit to which it is connected. Each backbone unit is labeled by its atoms and their bonds, and the sequence of labels is divided into repeat units. For most structures the repeat units are taken from a catalog learned from the MD cells of the training set, which contains every repeat unit found in at least two different cells or in a homopolymer cell. For the frames taken directly from these cells and for the reactive structures, the repeat units are found in each structure, with at most as many kinds of repeat unit as the source label of the structure names monomers. Stretches of a chain that do not form a complete repeat unit, such as chain ends, become grains of their own, and a chain with no repeat unit is one grain. Repeat-unit grains with fewer than eight atoms are merged with a bonded grain of the same repeat unit where one exists. Two classes of structures, identified from their source labels in OPoly26, use fixed rules instead. In peptoid chains, the bond between the backbone nitrogen of each residue and the carbonyl carbon of the preceding residue is cut, so that each residue is one grain. In lipids, every hydrocarbon tail of at least four carbon atoms is cut into grains of four carbon atoms, counted from the head group, with any remainder at the end of the tail as one more grain, and the rest of the molecule forms one grain. 

The initial grain assignments are further refined to reduce the occurrence of grains that have atomic contacts with other grains but lack neighbors in the inter-grain graph. A grain is considered for re-splitting if its nearest neighboring grain center is at least 14.5~\AA\ away and at least one of its atoms lies within 5~\AA\ of an atom in another grain. Splitting is attempted on the identified grain and its contacting grains in decreasing order of spatial extent, defined as the maximum distance from the grain center to its atoms. If the non-hydrogen atoms of the grain do not form one bonded piece, with bonds here defined by distances less than 1.25 times the sum of the covalent radii, the grain is first separated into its bonded pieces. Otherwise, it is cut at the bond between non-hydrogen atoms outside rings that divides its atoms, hydrogen atoms included, most evenly into two grains. If every bond between non-hydrogen atoms lies in a ring, the non-hydrogen atoms are divided into two halves at the median of their projections onto the principal axis of the grain. Hydrogen atoms are assigned to the resulting grains according to their nearest non-hydrogen atoms. This procedure is repeated until no grain satisfies the re-splitting criterion. The procedure is also terminated if no further split is possible for the selected grain or the grains in contact with it, or if 400 splitting iterations per frame are reached.

The model has 64 channels and $l_{\max}=1$, with three intra-grain blocks, one contact block and two inter-grain blocks. The inter-grain cutoff is 15~\AA, and the model contains 0.71 million parameters. It is trained with Adam in four stages using a batch size of 32 and a cosine learning-rate schedule. Two warm-up epochs are used in the first stage and one in each subsequent stage. In the first stage, the model is trained from random initialization for six passes through the training data at a learning rate of $2\times10^{-3}$. The loss function is the sum of the MAE of the energy per atom and 0.1 times the MAE of the force components. In the second stage, the model is trained for three passes with a force weight of 1 at a learning rate of $5\times10^{-4}$. In the third stage, training proceeds for three passes with the same settings but using the refined grain assignments described above, whereas the first two stages use the initial grain assignments. The elemental reference energies are initialized by least-squares fitting to the total energies of the training set and kept fixed during the first three stages. In the fourth stage, the model is trained for two passes at a learning rate of $2\times10^{-4}$, with corrections to the elemental reference energies optimized jointly with the model parameters. Only the training split of OPoly26 is used for training. The force weight is the same as that used in the training loss for each stage. 7net-Nano FT is the pretrained 7net-Nano model (three layers, cutoff 5.5~\AA fine-tuned by us on the same training frames after refitting its atomic reference energies. UMA-S-1.2 is the released model, evaluated by us on the same frames. Speeds are measured as described above for cells of about 20,000 atoms taken from the SimPoly data set.\cite{simm2026simpoly} UMA-S-1.2, which is not run with LunaTP, is timed with its calculator for the ASE over 100 steps with random displacements of 0.02~\AA, of which the first 10 are discarded.

\subsection{Diffusion model for MOFs}
We use the BW-DB data set\cite{boyd2019bwdb} with the training and validation sets of MOFFlow\cite{kim2025mofflow} and the test set of AtomMOF.\cite{kim2026atommof} Every structure is decomposed into metal clusters and organic linkers, and hydrogen atoms are removed. A metal cluster or linker longer than 15~\AA\ is cut at bonds that are not part of a ring, and infinite rod-shaped metal clusters are cut into their repeat units; every piece is then a building block of its own, and the building blocks are the grains. Each building block is given to the model as a template, a fixed reference geometry. 

The rigid model diffuses the lattice, the positions of the block centers and the orientations of the blocks; the lattice follows a variance-preserving process with a mean-reverting prior,\cite{zeni2025mattergen} and the positions and the orientations follow variance-exploding processes on the torus and on SO(3), respectively.\cite{jiao2023diffcsp,corso2023diffdock} The torsion model additionally diffuses the torsion angles of the rotatable bonds of the linkers and the metal clusters with at least four atoms\cite{jing2022torsional} and a small displacement of every atom of the linkers with at least four atoms and of the metal clusters with more than one atom, which is the deviation of the block from its template. The noise on a torsion angle is a wrapped normal distribution with the period of the rotational symmetry of the bond, and the noise on the displacements is a normal distribution from which the rigid motion of the block is removed.

The scores of the translation and of the rotation and the predicted noise of the lattice are read from the grain features after the inter-grain network as a vector, an axial vector and a symmetric tensor, respectively. The two further outputs of the torsion model are defined on atoms and bonds, whereas the inter-grain network gives one feature per grain. They are computed by two atom-level heads with separate weights, placed after the inter-grain network, each of which returns one vector $\mathbf{v}_a$ for every atom (Supplementary Note~1 and Supplementary Fig.~\ref{fig:s_atomhead}). The vectors of the second head are converted into the torsion score of each rotatable bond. For a bond between atoms $j$ and $k$ with unit vector $\mathbf{e}_{jk}$ along its axis, the score is the normalized torque
\begin{equation}
\tau_{jk}\frac{\sum_{a\in M}\bigl[(\mathbf{r}_a-\mathbf{r}_k)\times\mathbf{v}_a\bigr]\cdot\mathbf{e}_{jk}}{\bigl(\sum_{a\in M}|(\mathbf{r}_a-\mathbf{r}_k)_{\perp}|^{2}\bigr)^{1/2}},
\end{equation}
where $M$ is the set of atoms on the moving side of the bond, $\mathbf{r}_a$ is the position of atom $a$ and $\perp$ denotes the component perpendicular to the axis. The score is the torque multiplied by the handedness of the block, $+1$ or $-1$, which refers it to the angle of the template, and by a learned factor that depends on the rotational symmetry number of the bond.

The models have 128 channels for each irreducible representation of both parities up to $l_{\max}=2$, three intra-grain, one contact and five inter-grain interaction blocks, and cutoffs of 5.5~\AA\ for the intra-grain network, 6~\AA\ for the contact network and 20~\AA\ for the inter-grain network. The loss is the sum of the mean squared errors of the outputs, each with a target of unit variance, at a noise level drawn uniformly. The models are trained for 300 epochs with Adam, batches of 32 structures per GPU and a learning rate of $10^{-3}$ with warm-up and cosine decay. An exponential moving average of the parameters is kept during training, and the average at the epoch with the lowest validation loss is used.

Five structures are generated for every test structure with 1,000 denoising steps and compared, without relaxation, with the reference structure by the structure matcher of pymatgen\cite{ong2013pymatgen} (site tolerances of 0.3 and 0.5, length tolerance of 0.3 and angle tolerance of 10$^\circ$). All 19,792 structures of this test set are evaluated, and those that cannot be built from building blocks count as failures. Hydrogen atoms are removed from the reference structures before the comparison.

\subsection{Use of large language models}

We received assistance from Claude Code (Anthropic) in writing code and drafting the manuscript. The authors independently revised and finalized the code and manuscript, ensuring that the final text reflects their own words and scientific judgment. All code, results and text were reviewed and verified by the authors, who take full responsibility for the content of this work.

\section{Data availability}
The data sets from which this work starts are publicly available. The property benchmarks of molecular crystals and their splits are those released with MCRT.\cite{feng2025mcrt} The data for the EC/EMC electrolyte and the RDX crystal are those released in ref.~\citen{kang2026cgaaff}. The polymer potential is trained and evaluated on OPoly26,\cite{levine2025opoly26} and the polymer cells used for the speed measurements are taken from the SimPoly data set.\cite{simm2026simpoly} The MOF structures are those of BW-DB\cite{boyd2019bwdb} with the split of MOFFlow.\cite{kim2025mofflow} The checkpoints are available at \url{https://github.com/kang1717/EquiCG}.

\section{Code availability}
The EquiCG code, with the scripts for training and evaluation, is available at \url{https://github.com/kang1717/EquiCG}.

\section{Acknowledgements}
This work was supported by the Nano and Material Technology Development Program through the National Research Foundation of Korea (NRF) funded by the Ministry of Science and ICT (Project No. RS-2024-00407995 and No. RS-2025-02310288). Computational resources provided by KISTI Supercomputing Center (Project No. KSC-06-2026-BSG-00159) are gratefully acknowledged. 

\section{Author contributions}
S.K. conceived the theory and write the original code. J.C. and G.J. reviewed and further developed the code. J.C., G.J. and S.K. conducted numerical experiments, and prepared the manuscript. 

\section{Competing interests}
The authors declare no competing interests.

\bibliographystyle{naturemag}
\bibliography{refs}

\clearpage
\onecolumn
\setcounter{figure}{0}\setcounter{table}{0}
\renewcommand{\figurename}{Supplementary Fig.}
\renewcommand{\tablename}{Supplementary Table}
\renewcommand{\theHfigure}{S\arabic{figure}}
\renewcommand{\theHtable}{S\arabic{table}}
\thispagestyle{empty}
\begin{center}
\vspace*{2cm}
{\sffamily\bfseries\Large Supplementary Information}\\[14pt]
{\sffamily\bfseries\LARGE A universal coarse-grained architecture with equivariant tensor embeddings}\\[18pt]
{\sffamily\large Jinwoong Chae$^{1,\dagger}$, Gihyeon Jeon$^{1,\dagger}$ \& Sungwoo Kang$^{1,2\ast}$}\\[14pt]
\begin{minipage}{0.85\textwidth}\centering\sffamily\small
$^{1}$Computational Science Research Center, Korea Institute of Science and Technology (KIST), Seoul, Republic of Korea.\\[2pt] $^{2}$Division of Nanoscience and Technology, KIST School, University of Science and Technology (UST), Seoul, Republic of Korea.\\[6pt] $^{\dagger}$These authors contributed equally to this work and are listed in alphabetical order.\\[2pt] $^{\ast}$e-mail: sung.w.kang@kist.re.kr
\end{minipage}
\end{center}
\vspace{1.5cm}
\noindent{\sffamily\bfseries\large Contents}\\[6pt]
{\sffamily\small
\begin{tabular}{@{}l l@{}}
Supplementary Note 1 & Architecture of the diffusion model for metal--organic frameworks \\[3pt]
Supplementary Fig.~\ref{fig:s_arch} & Details of the EquiCG architecture \\
Supplementary Fig.~\ref{fig:s_nve} & Stability of molecular dynamics with EquiCG \\
Supplementary Fig.~\ref{fig:s_mofarch} & Architecture of the diffusion model for metal--organic frameworks \\
Supplementary Fig.~\ref{fig:s_atomhead} & Atom-level head of the torsion model \\[3pt]
Supplementary Table~\ref{tab:s_models} & Model specifications of the interatomic potentials of Fig.~\ref{fig:bespoke} \\
Supplementary Table~\ref{tab:s_opoly} & Errors of the universal potentials on the OPoly26 validation set, by category \\
Supplementary Table~\ref{tab:s_speed} & Speed of the universal potentials on bulk polymers \\
Supplementary Table~\ref{tab:s_const} & Constants of the EquiCG architecture \\
\end{tabular}}
\clearpage

\section{Supplementary Note 1: Architecture of the diffusion model for metal--organic frameworks}
The rigid and the torsion model for metal--organic frameworks (MOFs) share one network (Supplementary Fig.~\ref{fig:s_mofarch}), and the torsion model has additional atom-level heads, two for the linkers and two for the metal clusters (Supplementary Fig.~\ref{fig:s_atomhead}). Every building block is one grain. All feature vectors have 128 channels for each degree $l=0$, 1 and 2 and each parity.

\begin{figure}[p]
\centering
\includegraphics[width=\textwidth]{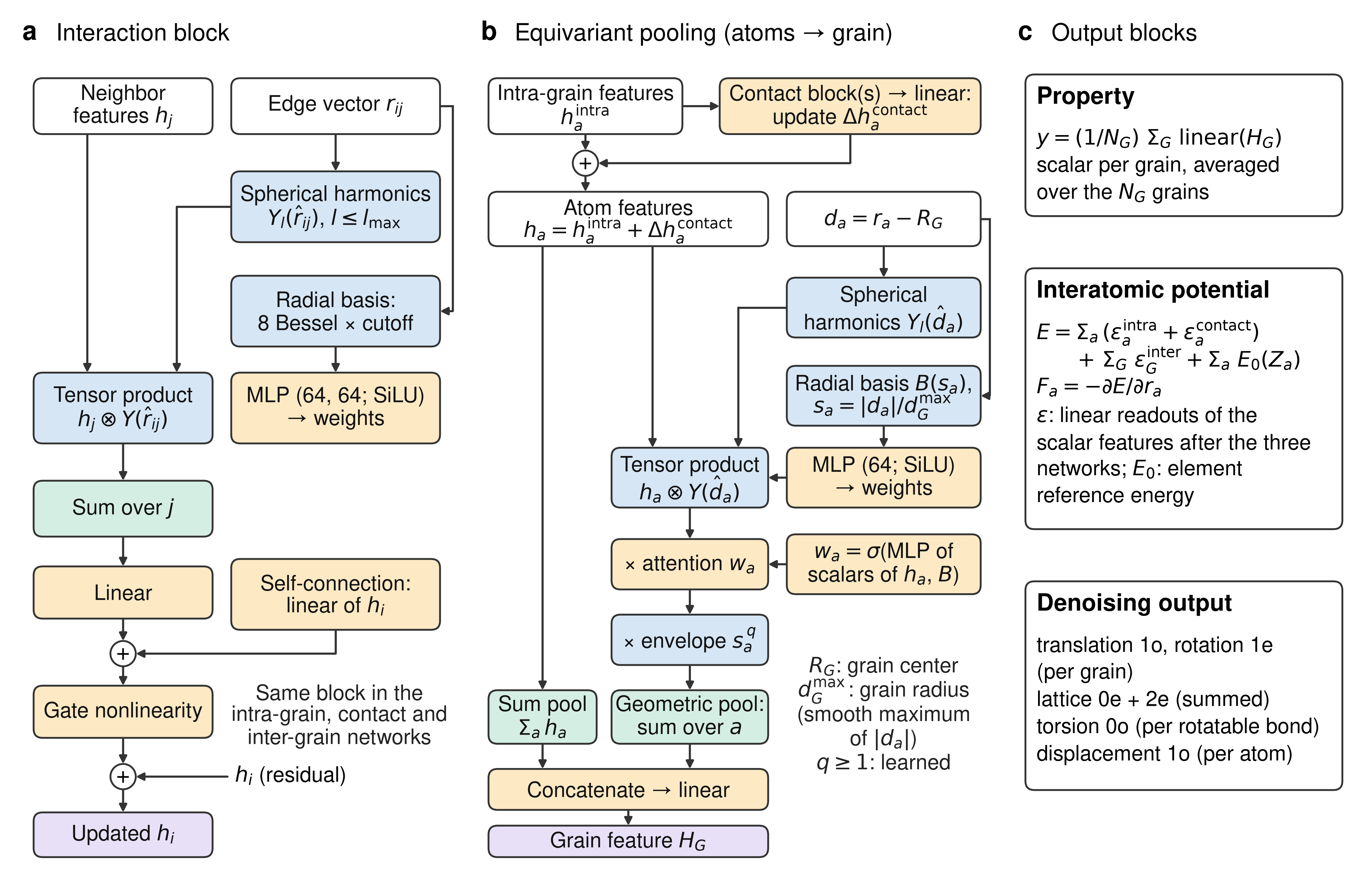}
\caption{\textbf{Details of the EquiCG architecture.} \textbf{a}, Interaction block used in the intra-grain, contact and inter-grain networks. \textbf{b}, Equivariant pooling of the atomic features of a grain into the grain feature. The atomic features are the intra-grain features plus the update of the contact network; their sum pooling and attention-weighted geometric pooling are concatenated and passed through a linear layer. \textbf{c}, Output block for property prediction, for interatomic potentials and for the denoising outputs of diffusion models, with the irreducible representation of each output.
}
\label{fig:s_arch}
\end{figure}

\begin{figure}[h!]
\centering
\includegraphics[width=0.8\textwidth]{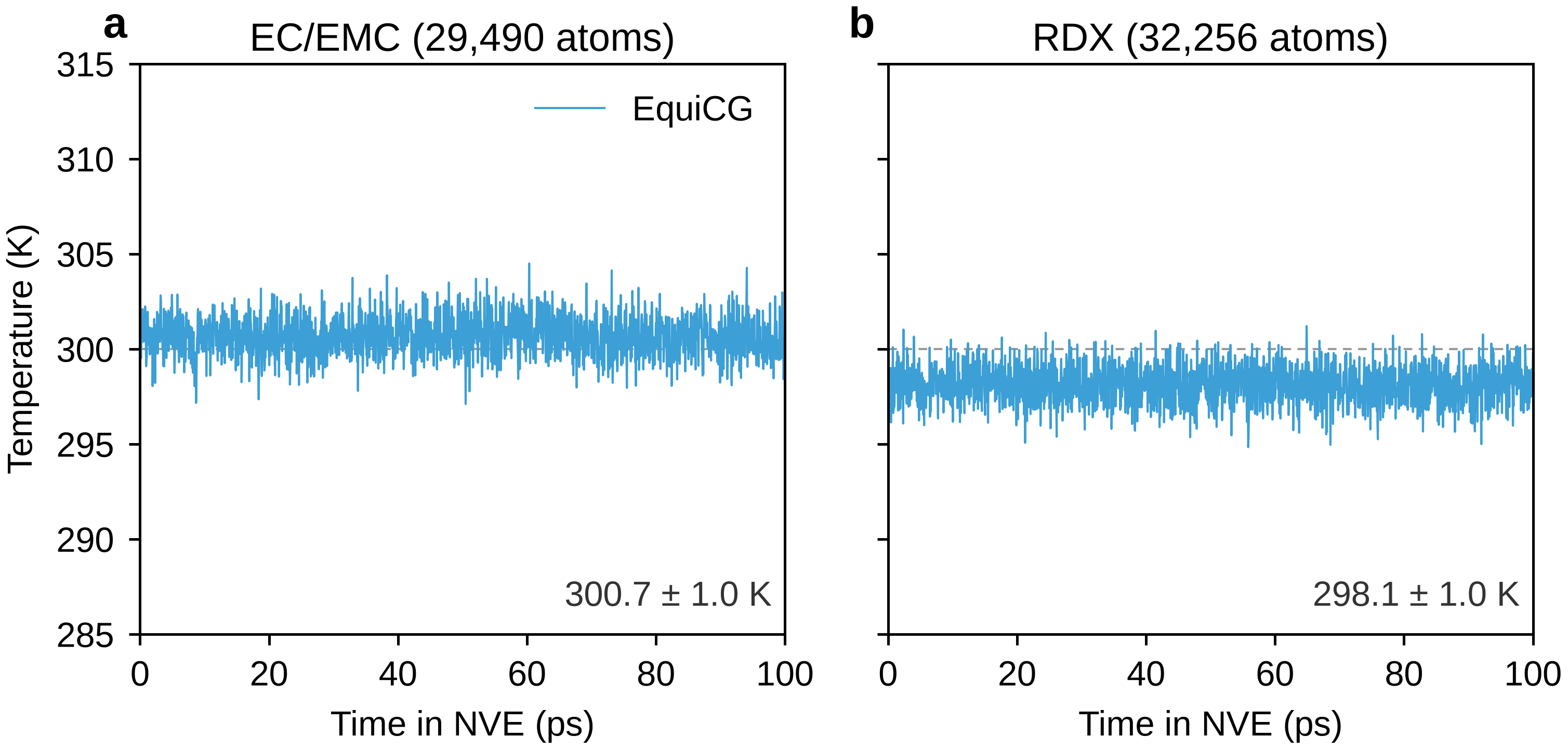}
\caption{\textbf{Stability of molecular dynamics with EquiCG.} Temperature during 100~ps of microcanonical (NVE) dynamics with the bespoke EquiCG models, after 10~ps of equilibration at 300~K. \textbf{a}, EC/EMC electrolyte (29,490 atoms). \textbf{b}, RDX crystal (32,256 atoms). The time step is 0.5~fs. The mean and the standard deviation of the temperature are given in each panel; the dashed line marks 300~K.}
\label{fig:s_nve}
\end{figure}

\begin{figure}[p]
\centering
\includegraphics[width=0.8\textwidth]{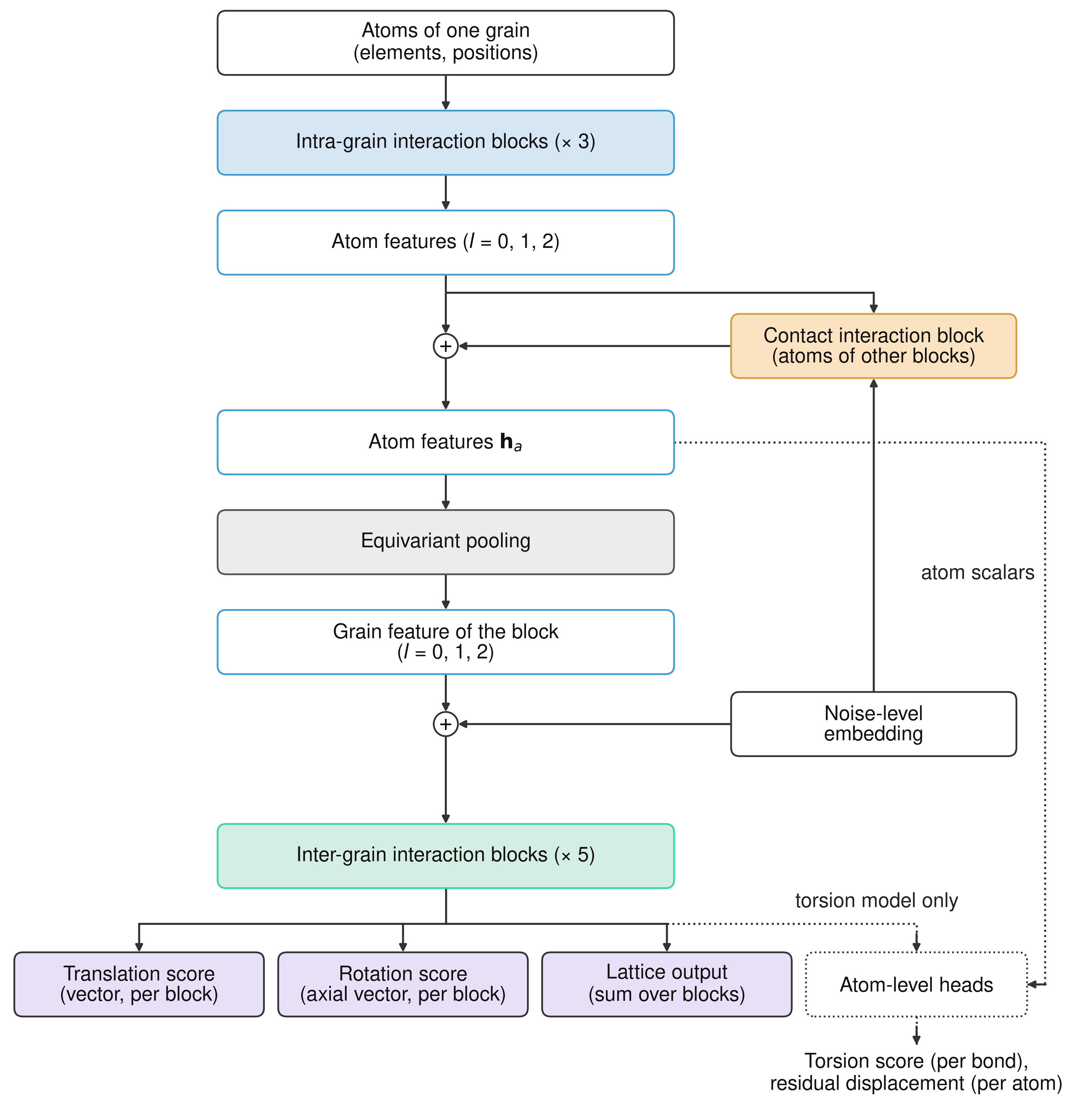}
\caption{\textbf{Architecture of the diffusion model for metal--organic frameworks.} Three intra-grain interaction blocks give features of degree 0, 1 and 2 for the atoms of one grain. A contact interaction block adds the messages from atoms of other blocks to these features, and equivariant pooling combines the resulting atomic features $\mathbf{h}_a$ into the grain feature of the block. The embedding of the noise level is added to the grain features and also enters the contact block, and five inter-grain interaction blocks pass messages between the blocks. The scores of the translation and of the rotation and the lattice output are linear readouts of the final grain features. Dotted lines mark the atom-level heads of the torsion model (Supplementary Fig.~\ref{fig:s_atomhead}). The model is described in Supplementary Note~1.}
\label{fig:s_mofarch}
\end{figure}

\begin{figure}[p]
\centering
\includegraphics[width=0.8\textwidth]{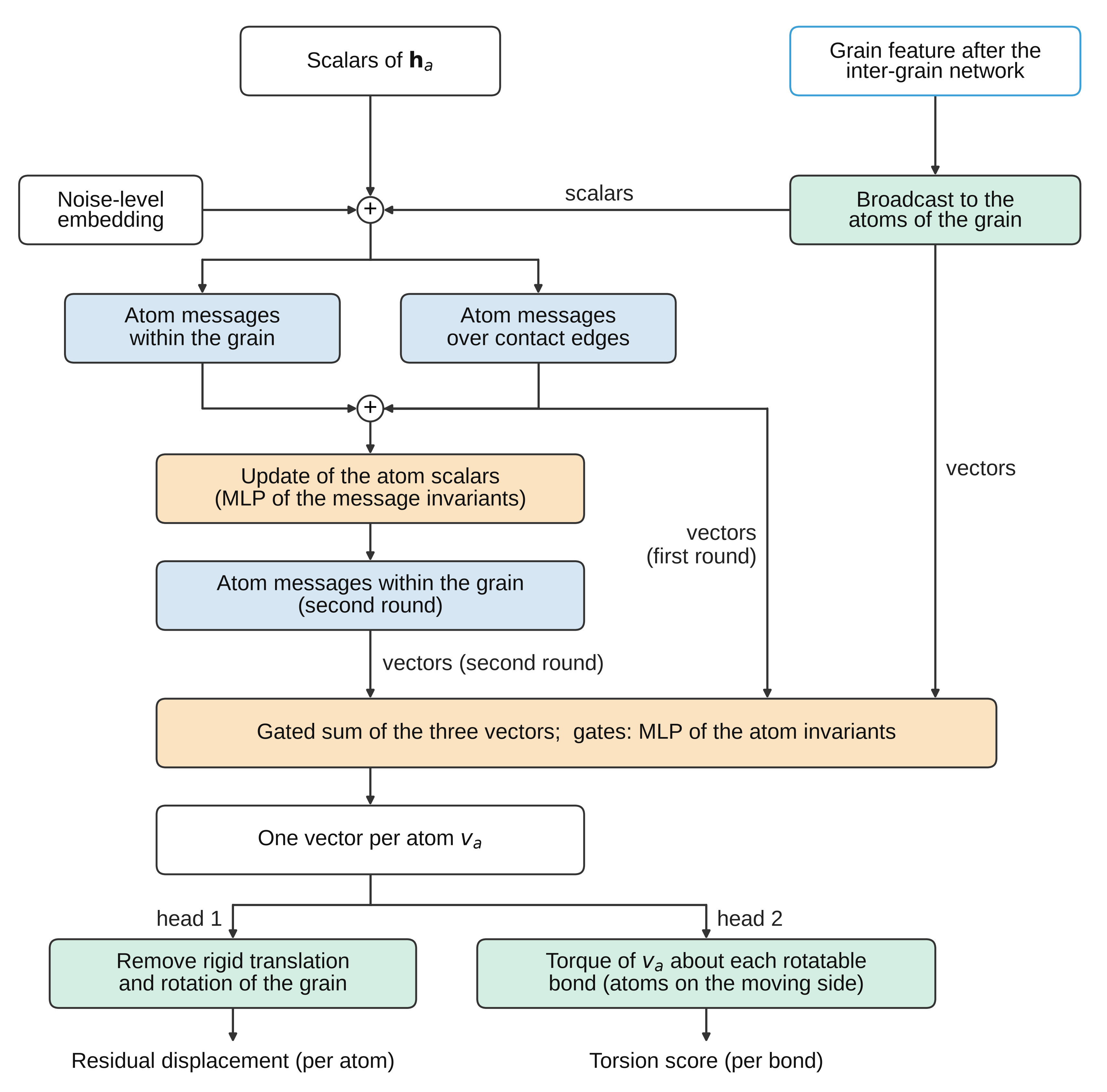}
\caption{\textbf{Atom-level head of the torsion model.} The scalar components of the atomic feature $\mathbf{h}_a$, the embedding of the noise level and the scalar components of the grain feature after the inter-grain network, which is broadcast to the atoms of the grain, are added. Messages are passed between the atoms of the same grain and, in the first round, over the contact edges to atoms of neighboring grains. The vector parts of the two rounds and of the grain feature are combined by a gated sum into one vector per atom, $\mathbf{v}_a$. The model has two such heads with separate weights for the linkers, and two more for the metal clusters: the first gives the predicted noise of the residual displacement of each atom after the rigid motion of the grain is removed, and the second gives the torsion score of each rotatable bond as the torque of $\mathbf{v}_a$ about the bond.
}
\label{fig:s_atomhead}
\end{figure}

\textbf{Relation to Fig.~\ref{fig:overview}b.} The network has the layout of the property models and the interatomic potentials: an intra-grain network on the atoms of each block, a contact interaction block between atoms of different blocks, equivariant pooling into grain features and an inter-grain network, built from the same interaction block (Supplementary Fig.~\ref{fig:s_arch}a) and the same pooling (Supplementary Fig.~\ref{fig:s_arch}b). What a diffusion model needs in addition is an embedding of the noise level, which is added to the grain features and enters the contact block, and, in the torsion model, the atom-level heads after the inter-grain network.

\textbf{Intra-grain network.} The atoms of one building block form a graph with a cutoff of 5.5~\AA, without atoms of other blocks. The elements are embedded, and three interaction blocks (Supplementary Fig.~\ref{fig:s_arch}a) are applied to this graph; their output is a feature of degree 0, 1 and 2 for every atom. In the rigid model, these features are computed in the frame of the block template and rotated to the orientation of every copy of the block in the cell with the Wigner matrices of its rotation; for a copy that is the mirror image of the template, the features of odd parity change sign. In the torsion model, every block has its own shape, and the features are computed directly from the positions of its atoms in the cell, which gives the same result without the rotation. The handedness of chiral blocks is therefore carried by the atomic features themselves. In the rigid model blocks of the same type have the same shape, so that the intra-grain features are computed once for each type; in the torsion model every block has its own noisy shape, and they are computed for each block. In the torsion model a linear function of one further scalar is added to the scalar features of each atom: the frequency with which atoms of the same chemical environment are bonded to another block in the training set. The intra-grain network is trained together with the rest of the model.

\textbf{Noise-level embedding.} The embedding is given by a multilayer perceptron acting on sinusoidal functions of the noise level and on the logarithms of the cell volume and of the number of atoms. It is added to the scalar components of every grain feature before the inter-grain network, and it enters the contact block and the atom-level heads as described below.

\textbf{Contact block.} One interaction block acts on the atoms over the edges between atoms of different blocks within 6~\AA, with periodic images, and gives the atomic feature $\mathbf{h}_a=\mathbf{h}_a^{\mathrm{intra}}+\Delta\mathbf{h}_a^{\mathrm{contact}}$. Only the part of the update that is due to the messages is added: $\Delta\mathbf{h}_a^{\mathrm{contact}}$ is the difference between the gated output of the block with and without the summed messages, so that an atom without contacts keeps its intra-grain feature. A linear function of the noise-level embedding is added to the scalar input of the block, and $\Delta\mathbf{h}_a^{\mathrm{contact}}$ is multiplied by a learned function of the noise level, which equals 1 at initialization and allows the contacts to be weighted down while the structure is still random.

\textbf{Pooling.} The atomic features $\mathbf{h}_a$ of a block are combined into one grain feature by equivariant pooling (Supplementary Fig.~\ref{fig:s_arch}b): the sum of the atomic features, divided here by the square root of the number of atoms, and the attention-weighted geometric pooling with the spherical harmonics of the atomic positions relative to the center of the block are concatenated and reduced by a linear layer to features of degree 0, 1 and 2. Because the contacts differ between copies of a block, the pooling is done for every block in the cell.

\textbf{Inter-grain network.} The nodes are the blocks at their centers, and two blocks are connected when their centers are closer than 20~\AA, with periodic images. Five interaction blocks of the same form as in the intra-grain network (Supplementary Fig.~\ref{fig:s_arch}a) are applied.

\textbf{Output block.} Three linear layers read the outputs from the final grain features: a vector for the score of the translation of each block, from which the mean over the blocks of the crystal is subtracted; an axial vector for the score of the rotation of each block; and a scalar and a tensor of degree 2 for each block, which are summed over the blocks of the crystal and give the symmetric matrix of the lattice output.

\textbf{Atom-level heads of the torsion model.} The torsion score of every rotatable bond and the predicted noise of the residual displacement of every atom are computed by two atom-level heads after the inter-grain network (Supplementary Fig.~\ref{fig:s_atomhead}). The metal clusters have a second pair of heads of the same form with separate weights. They take the scalar components of the atomic features $\mathbf{h}_a$, the final grain features, which are broadcast to the atoms of each block, and the noise-level embedding, and they pass messages between the atoms of the same block and over the contacts to atoms of other blocks. Their steps are shown in Supplementary Fig.~\ref{fig:s_atomhead}, and the conversion of their output into the torsion score is described in Methods.

\clearpage

\clearpage

\newsavebox{\sitablebox}

\begin{table}[p]\centering
\caption{\textbf{Model specifications of the interatomic potentials of Fig. 3.} Irreps are written as multiplicity x degree and parity (e, even; o, odd). Parameters, number of trainable parameters.}\label{tab:s_models}
\footnotesize
\begin{lrbox}{\sitablebox}\begin{adjustbox}{max width=\textwidth}\begin{tabular}{l >{\raggedright\arraybackslash}p{2.6cm} c >{\raggedright\arraybackslash}p{2.6cm} c c >{\raggedright\arraybackslash}p{2.6cm}}
\toprule
 & \multicolumn{2}{c}{EC/EMC} & \multicolumn{2}{c}{RDX} & \multicolumn{2}{c}{Universal (both systems)} \\ \cmidrule(lr){2-3}\cmidrule(lr){4-5}\cmidrule(lr){6-7}
 & \textbf{EquiCG} & 7net-bespoke & \textbf{EquiCG} & 7net-bespoke & 7net-Nano & 7net-Omni \\
\midrule
Graph nodes & atoms and grains & atoms & atoms and grains & atoms & atoms & atoms \\
Channels per irrep & 32 & 64 & 32 & 64 & 32 & 128 ($l$ = 0), 64 ($l$ = 1), 32 ($l$ = 2, 3) \\
$l_{\max}$ & 1 & 1 & 1 & 1 & 2 & 3 \\
Hidden irreps & intra: 32x0e+32x1o, then 32x0e+32x1e+32x1o; contact, grain and inter: 32x0e+32x0o+32x1e+32x1o & 64x0e+64x1o & intra: 32x0e+32x1o, then 32x0e+32x1e+32x1o; contact, grain and inter: 32x0e+32x0o+32x1e+32x1o & 64x0e+64x1o & 32x0e+32x1o+32x2e & 128x0e+64x1o+32x2e+32x3o (layers 1, 4); with both parities of every l in layers 2, 3 \\
Interaction layers & 2 intra + 1 contact + 2 inter & 5 & 2 intra + 1 contact + 2 inter & 5 & 3 & 5 \\
Cutoff (\AA) & 5 (intra), 5 (contact), 10 (inter, grain centers) & 5.0 & 5 (intra), 5 (contact), 14 (inter, grain centers) & 6.0 & 5.5 & 6.0 \\
Radial basis & 8 Bessel & 8 Bessel & 8 Bessel & 8 Bessel & 8 Bessel & 8 Bessel \\
Chemical species & 6 & 6 & 4 & 4 & 119 & 119 \\
\midrule
Parameters & 206,695 & 529,327 & 206,629 & 430,895 & 103,401 & 25,759,631 \\
\midrule
Training set & EC/EMC & EC/EMC & RDX & RDX & pretrained & pretrained \\
Loss & RMSE & MSE & RMSE & MSE & -- & -- \\
Force weight in the loss & 1.0 & 0.1 & 1.0 & 10 & -- & -- \\
Optimizer, learning rate & Adam, 5$\times10^{-4}$ & Adam, 5$\times10^{-3}$ & Adam, 5$\times10^{-4}$ & Adam, 5$\times10^{-3}$ & -- & -- \\
Learning-rate schedule & cosine, 1 warm-up epoch & exponential, $\gamma$ = 0.99 & cosine, 1 warm-up epoch & exponential, $\gamma$ = 0.99 & -- & -- \\
Batch size & 16 & 16 & 4 & 2 & -- & -- \\
Epochs & 40 & 200 & 300 & 200 & -- & -- \\
\bottomrule
\end{tabular}\end{adjustbox}\end{lrbox}
\usebox{\sitablebox}\par\vspace{3pt}
\begin{minipage}{\wd\sitablebox}\footnotesize\raggedright
The 7net-bespoke entries are the settings stored in the checkpoints released with ref.~\citen{kang2026cgaaff} (EC/EMC and RDX: 5 layers, 64 channels; the models whose errors are reported in ref.~\citen{kang2026cgaaff}). 7net-Nano and 7net-Omni are the pretrained universal models and were not trained further; 7net-Omni was run with its MPA modality. The EquiCG models were initialized from models of the same architecture trained with a mean-absolute-error loss. For EquiCG the inter-grain cutoff is measured between grain centers.
\end{minipage}
\end{table}

\begin{table}[p]\centering
\caption{\textbf{Errors of the universal potentials on the OPoly26 validation set, by category.} Mean absolute error (MAE) of the total energy, of the energy per atom and of the force components on the 191,611 neutral singlet frames of the validation set. Frames, number of frames in the category.}\label{tab:s_opoly}
\footnotesize
\begin{lrbox}{\sitablebox}\begin{adjustbox}{max width=\textwidth}\begin{tabular}{l r ccc ccc ccc}
\toprule
 & & \multicolumn{3}{c}{Energy MAE, total (meV)} & \multicolumn{3}{c}{Energy MAE, per atom (meV\,atom$^{-1}$)} & \multicolumn{3}{c}{Force MAE (meV\,\AA$^{-1}$)} \\ \cmidrule(lr){3-5}\cmidrule(lr){6-8}\cmidrule(lr){9-11}
Category & Frames & \textbf{EquiCG} & \makecell{7net-Nano\\FT} & \makecell{UMA-\\S-1.2} & \textbf{EquiCG} & \makecell{7net-Nano\\FT} & \makecell{UMA-\\S-1.2} & \textbf{EquiCG} & \makecell{7net-Nano\\FT} & \makecell{UMA-\\S-1.2} \\
\midrule
High-entropy copolymers & 103{,}590 & 186.9 & 132.7 & 9.6 & 1.04 & 0.73 & 0.053 & 50.4 & 35.9 & 3.2 \\
Alternating copolymers & 30{,}921 & 188.5 & 146.3 & 9.2 & 1.03 & 0.78 & 0.049 & 47.6 & 35.1 & 3.0 \\
Homopolymers & 4{,}021 & 208.9 & 163.3 & 8.8 & 1.26 & 0.93 & 0.051 & 49.4 & 35.1 & 2.8 \\
Peptoids & 29{,}039 & 170.9 & 122.8 & 7.8 & 1.01 & 0.71 & 0.045 & 46.3 & 34.6 & 3.1 \\
Lipids & 6{,}821 & 130.5 & 151.8 & 5.5 & 1.04 & 1.20 & 0.044 & 33.3 & 26.3 & 2.0 \\
Solvated polymers & 8{,}431 & 168.9 & 142.3 & 10.1 & 0.89 & 0.72 & 0.052 & 36.1 & 27.0 & 2.4 \\
Ion-inserted polymers & 3{,}423 & 264.1 & 189.8 & 16.5 & 1.72 & 1.24 & 0.11 & 50.7 & 35.1 & 3.2 \\
Reactivity & 5{,}365 & 486.3 & 477.4 & 130.2 & 5.04 & 5.08 & 1.38 & 80.3 & 65.5 & 14.8 \\
\midrule
All & 191{,}611 & 192.2 & 145.8 & 12.6 & 1.16 & 0.89 & 0.089 & 48.6 & 35.3 & 3.3 \\
\bottomrule
\end{tabular}\end{adjustbox}\end{lrbox}
\usebox{\sitablebox}\par\vspace{3pt}
\begin{minipage}{\wd\sitablebox}\footnotesize\raggedright
All three models were evaluated by us on the same frames. UMA-S-1.2 is the released checkpoint, which was trained on OPoly26 together with other data sets.
\end{minipage}
\end{table}

\begin{table}[p]\centering
\caption{\textbf{Speed of the universal potentials on bulk polymers.} Time per molecular-dynamics step (energy and forces) and speed at a 1 fs time step for periodic cells of about 20,000 atoms on one RTX PRO 6000 Blackwell GPU (96 GB). The tensor products of EquiCG and the 7net models are computed with LunaTP. Grains, number of grains of the EquiCG model.}\label{tab:s_speed}
\footnotesize
\begin{lrbox}{\sitablebox}\begin{adjustbox}{max width=\textwidth}\begin{tabular}{l rr cccc cccc}
\toprule
 & & & \multicolumn{4}{c}{Time per step (ms)} & \multicolumn{4}{c}{Speed (ns\,day$^{-1}$ per $10^4$ atoms)} \\ \cmidrule(lr){4-7}\cmidrule(lr){8-11}
Polymer & Atoms & Grains & \textbf{EquiCG} & \makecell{7net-\\Nano FT} & \makecell{UMA-\\S-1.2} & \makecell{7net-\\Omni} & \textbf{EquiCG} & \makecell{7net-\\Nano FT} & \makecell{UMA-\\S-1.2} & \makecell{7net-\\Omni} \\
\midrule
Polypropylene (PP) & 19{,}728 & 2{,}016 & 50.0 & 162.0 & 6188.8 & 444.7 & 3.41 & 1.05 & 0.028 & 0.38 \\
PC & 20{,}088 & 864 & 43.1 & 189.3 & 6231.6 & 397.8 & 4.03 & 0.92 & 0.028 & 0.44 \\
Ultem & 20{,}520 & 432 & 40.7 & 177.3 & 6172.5 & 443.4 & 4.35 & 1.00 & 0.029 & 0.40 \\
PPDMC & 20{,}736 & 576 & 48.6 & 195.9 & 6916.6 & 470.3 & 3.69 & 0.91 & 0.026 & 0.38 \\
\bottomrule
\end{tabular}\end{adjustbox}\end{lrbox}
\usebox{\sitablebox}\par\vspace{3pt}
\begin{minipage}{\wd\sitablebox}\footnotesize\raggedright
The polypropylene cell is an equilibrated amorphous cell and the others are densely packed oligomer cells (PolyPack), all from the SimPoly data set, replicated to about 20,000 atoms; the names are those of that data set. The Ultem cell is the one of Fig. 4b. 7net-Nano FT is the model of Fig. 4 and Supplementary Table~\ref{tab:s_opoly}; 7net-Omni is the pretrained model. EquiCG and the 7net models are timed as the mean of 20 calls after 10 warm-up calls, with random displacements of 0.01~\AA\ before each call; for 7net-Nano FT on Ultem the median of three such runs is given. UMA-S-1.2, which is not run with LunaTP, is timed over 100 steps with random displacements of 0.02~\AA, of which the first 10 are discarded; it was run in its general `batch' inference mode, because its faster modes ran out of memory at this size.
\end{minipage}
\end{table}

\begin{table}[p]\centering
\caption{\textbf{Constants of the EquiCG architecture.} These values are the same in all models of this work.}\label{tab:s_const}
\footnotesize
\begin{tabular}{l p{0.6\textwidth}}
\toprule
\multicolumn{2}{l}{\textit{Interaction block}} \\
Radial basis & 8 Bessel functions, multiplied by a polynomial cutoff ($p=6$) \\
Multilayer perceptron of $R$ & two hidden layers of 64 units, SiLU \\
Gate nonlinearity & SiLU (even scalars), tanh (odd scalars), sigmoid (gates) \\
\midrule
\multicolumn{2}{l}{\textit{Equivariant pooling}} \\
Grain radius $d_G^{\max}$ & mean of $d_a$ with weights $\exp(d_a/\tau)$, $\tau=0.2$~\AA; lower bound 0.5~\AA \\
Radial basis & 8 Gaussian functions $\exp[-(s_a-\mu_k)^2/\Delta^2]$, $\mu_k=(k-1)\Delta$, $\Delta=1/7$ \\
Multilayer perceptron of $R_{\mathrm{p}}$ & one hidden layer of 64 units, SiLU \\
Attention weight $w_a$ & sigmoid of a multilayer perceptron (one hidden layer of 64 units, SiLU) \\
Exponent of the envelope & $q=1+\mathrm{softplus}(\cdot)$, learned \\
Smoothing length $\epsilon$ & 0.1~\AA \\
\bottomrule
\end{tabular}
\end{table}

\end{document}